\documentclass[aps,pra,nofootinbib,reprint,longbibliography]{revtex4-2}
\usepackage[T1]{fontenc}
\usepackage{amsmath,amssymb,bm,graphicx,booktabs,xcolor}
\usepackage[colorlinks=true,citecolor=blue,linkcolor=blue,urlcolor=blue]{hyperref}
\numberwithin{equation}{section}
\renewcommand{\theequation}{\arabic{section}.\arabic{equation}}
\newcommand{\eq}[2]{\begin{align}\label{#1}#2\end{align}}
\newcommand{\Eq}[1]{\eqref{#1}}

\newcommand{\pa}{\partial}
\newcommand{\Om}{\Omega}
\newcommand{\ga}{\gamma}

\newcommand{\dd}{\mathrm d}
\newcommand{\as}{\mathrm{as}}
\newcommand{\ren}{\mathrm{ren}}
\newcommand{\reg}{\mathrm{reg}}
\makeatletter
\newcommand{\printfilename}{%
	\texttt{\detokenize\expandafter{\jobname}}%
}
\makeatother

\begin{document}

\title{Casimir energy of a scalar field in an annulus in rotating coordinates}
\author{M. Bordag}
\affiliation{Bogoljubov Laboratory of Theoretical Physics, Joint Institute for Nuclear Research, Dubna, Russia}
\affiliation{Institute for Theoretical Physics, Leipzig University, Germany}
\author{I. G. Pirozhenko}
\author{O. V. Teryaev}
\affiliation{Bogoljubov Laboratory of Theoretical Physics, Joint Institute for Nuclear Research, Dubna, Russia}
\affiliation{Dubna State University, Dubna, Russia}
\author{D. V. Prokhorov}
\affiliation{Bogoljubov Laboratory of Theoretical Physics, Joint Institute for Nuclear Research, Dubna, Russia}
\date{December 14, 2026}
\begin{abstract}
We calculate the vacuum energy of a massless scalar field in the annulus between two concentric Dirichlet circles in uniformly rotating coordinates in $(2+1)$ dimensions. Analytic continuation of the zeta-regularized frequency sum gives a pole independent of the angular velocity. The finite rotational correction is the sum of two terms, one for each boundary; the Casimir interaction is independent of rotation. The calculation corrects the earlier disk result: the terms proportional to $|\Omega|^3$ cancel, leaving positive corrections at orders $\Omega^2$ and $\Omega^4$. At fixed gap, the large-radius limit of the static energy per unit mean circumference reproduces the Casimir energy per unit length of two parallel Dirichlet lines. We also obtain the first static curvature correction. At fixed tangential speed, the rotational correction per unit length vanishes in this limit.
\end{abstract}
\maketitle

\section{\label{T1}Introduction}
Rotating coordinates can change the generator used to define the vacuum energy even when the quantum state and the boundaries remain unchanged. This question is relevant to rotating matter, including the quark-gluon plasma, although an ideal free field is only a simplified model of such systems \cite{brag24-110-014511,brag24-852-138604}. Scalar fields provide a useful setting in which the spectral and regularization issues can be followed explicitly.

In an earlier paper \cite{bord25-150-52001}, two of the present authors calculated the zeta-regularized energy for a scalar field on a disk. Here we extend the calculation to an annulus. An inner boundary permits a separation of the individual boundary terms from a finite interaction and allows a controlled limit towards parallel lines. We also correct the analytic continuation to \(s=0\) used in the earlier calculation of the disk’s vacuum energy. The term linear in $s$ must be retained because it multiplies a zeta-function pole. In addition, the real-axis cut generated in the contour deformation has the opposite orientation to that used for its contribution in the earlier calculation. Both corrections matter for the finite energy. In particular, the apparent nonanalytic cubic term does not survive in the complete result.

We work in flat spacetime, described by rotating coordinates, and impose $|\Omega|R<1$, where $\Omega$ is the angular velocity. The rotating time-translation generator  $\partial_t$ is then timelike throughout the cavity. This coordinate description is an exact one within special relativity. It does not introduce spacetime curvature, and the restriction on $R$ concerns the rotating observers and the positive-frequency split, rather than a failure of the coordinate transformation. The role of the boundary in defining rotating quantum states is discussed, for example, in \cite{ambr14-734-296}.

Previous work also considered fields on a circle \cite{cher1203.6588,cher13-87-025021}, rotating backgrounds with magnetic fields \cite{liuz18-120-032001,guot22-106-094010}, and Casimir cavities in weak gravitational fields \cite{nour10-82-044047,beze14-89-044015,naza15-75-501}. These settings need not define the same energy as the spectral sum considered below.

We work in $(2+1)$ dimensions, with two concentric circles as boundaries. Including an axial momentum integral would change the dimensional dependence and is necessary for a quantitative comparison with plates in $(3+1)$ dimensions. The ultraviolet pole is independent of $\Omega$, so its subtraction is the same as for the static annulus.

 We use $\hbar=c=1$.

\section{\label{T2}General formulas}
Let $R_0<R$ be the inner and outer radii. Write the inertial polar angle as $\theta=\varphi+\Omega t$. The Minkowski line element becomes
\eq{2.1}{ds^2=(1-\Omega^2r^2)\dd t^2-2\Omega r^2\dd t\dd\varphi-\dd r^2-r^2\dd\varphi^2.}
The massless Klein--Gordon equation is
\eq{2.2}{\left[(\pa_t-\Omega\pa_\varphi)^2-\pa_r^2-\frac1r\pa_r-\frac1{r^2}\pa_\varphi^2\right]\phi=0.}
For a mode $e^{-i\omega t+il\varphi}\psi_{l,n}(r)$, $l\in\mathbb Z$, the radial equation reads
\eq{2.3}{\left[-\pa_r^2-\frac1r\pa_r+\frac{l^2}{r^2}\right]\psi_{l,n}=\lambda_{l,n}^2\psi_{l,n},\qquad \omega_{l,n}=\lambda_{l,n}-\Omega l.}
The sign in the radial equation follows directly from $(\omega+\Omega l)^2=\lambda^2$. The spatial eigenvalues depend on $|l|$ and are independent of $\Omega$.

By imposing Dirichlet boundary conditions on the solutions of \Eq{2.3} for $r=R$ and $r=R_0$, we obtain mode-generating (characteristic) functions.  For the disk and the annulus, respectively, real mode-generating (characteristic) functions can be chosen as
\eq{2.4}{\begin{aligned}
\Phi_s(k)&=k^{-|l|}J_{|l|}(kR),\\
\Phi_d(k)&=J_{|l|}(kR_0)Y_{|l|}(kR)-Y_{|l|}(kR_0)J_{|l|}(kR).
\end{aligned}}
Let $\lambda_{l,n}$, $n=1,2,\ldots$ denote their positive zeros. The powers of $k$ remove the apparent zero at $k=0$ in the disk case; the annulus cross-product is already regular there. A remaining normalization factor independent of $k$ has no effect on either the zeros or $\pa_k\ln\Phi_l(k)$.

On the imaginary axis $k=i\xi$, these functions read
\eq{2.5}{\begin{aligned}
\Phi_s(i\xi)\ &= \xi^{-|l|}I_{|l|}(\xi R),
\\
	\widehat{\Phi}_d(i\xi)&:=\frac{\pi}{2}\Phi_d(i\xi)\\
&\quad=I_{|l|}(\xi R)K_{|l|}(\xi R_0)-K_{|l|}(\xi R)I_{|l|}(\xi R_0).
\end{aligned}}
We use $\widehat{\Phi}_d$ on the imaginary axis. The constant normalization does not change the logarithmic derivative.

The radial Rayleigh quotient, that is, the expectation value of the radial operator divided by the squared norm, can be written explicitly. Integration by parts with Dirichlet conditions gives
\eq{2.6}{\lambda_{l,n}^2=\frac{\displaystyle\int_{R_0}^R\dd r\left(r|\psi'_{l,n}|^2+\frac{l^2}{r}|\psi_{l,n}|^2\right)}{\displaystyle\int_{R_0}^R\dd r\,r|\psi_{l,n}|^2}>\frac{l^2}{R^2}.}
The derivative term is positive for a nonzero Dirichlet eigenfunction, and $r^{-2}\ge R^{-2}$ throughout the interval. Hence $\lambda_{l,n}>|l|/R$ for $l\ne0$, and every $\omega_{l,n}$ is positive when $|\Omega|R<1$. There is no crossing through zero frequency in the domain considered here, hence no instability.

The vacuum energy is half the sum of the positive rotating frequencies. In zeta-function regularization \cite{bord25-150-52001},
\eq{2.7}{E_0(s,\Omega)=\frac{\mu^{2s}}2\sum_{l=-\infty}^{\infty}\sum_{n=1}^{\infty}(\lambda_{l,n}-\Omega l)^{1-2s},\qquad \Re s>\frac32,
}
where $\mu$ is an arbitrary inverse-length scale.

We must continue $E_0(s,\Omega)$ to $s=0$ and fix the ambiguity introduced by regularization. Below, we split the energy into several parts, some of which are finite at $s=0$. In the remaining parts, we subtract and add asymptotic expansions of the corresponding Bessel functions. The subtracted contribution is called numerical because it is finite at $s=0$ and can be calculated numerically. The added asymptotic contribution can be continued analytically. As will be seen, the divergences in \Eq{2.7} are the same as for the disk or annulus without rotation. Their renormalization follows the static case; see, for example, Kirsten's book \cite{kirsten01}.

Pairing the angular indices before continuation gives
\eq{2.8}{\begin{aligned}
E_0(s,\Omega)&=E_{l=0}(s)+\frac{\mu^{2s}}2\sum_{l=1}^{\infty}\sum_n\\
&\quad \left[(\lambda_{l,n}-\Omega l)^{1-2s}+(\lambda_{l,n}+\Omega l)^{1-2s}\right].
\end{aligned}}
For $|\Omega|R<1$, the ratio $|\Omega|l/\lambda_{l,n}$ is uniformly smaller than one. This bound permits an expansion of the paired summand in even powers of $\Omega$.

\section{\label{T3}Calculation of the vacuum energy}
The calculation has two separate steps. First, we replace the sum over the radial eigenvalues by a contour integral and separate its imaginary-axis and real-cut contributions. Second, within each contribution we separate the inner boundary, the outer boundary, and their interaction. We keep this separation throughout the subtraction and the analytic continuation.

\begin{figure}[tb]
\includegraphics[width=\columnwidth]{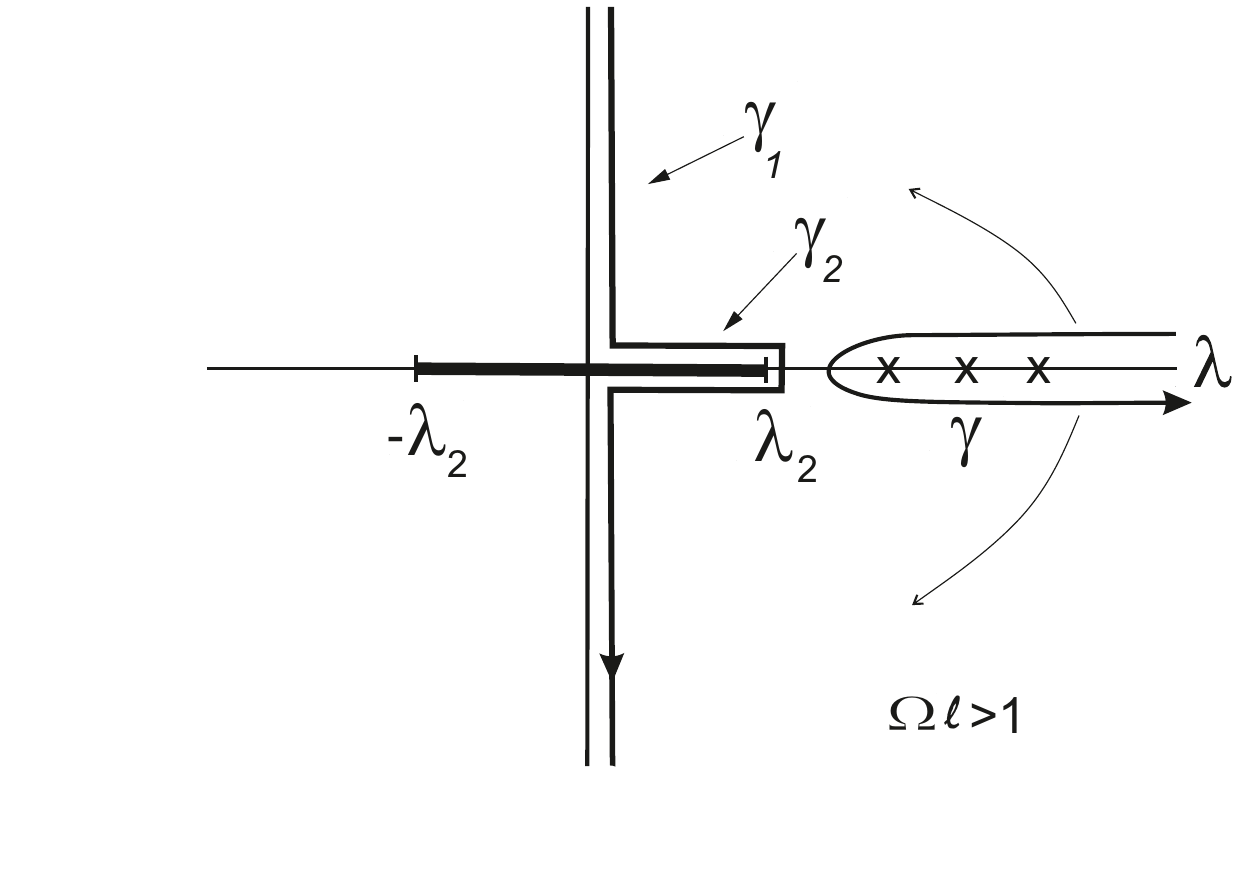}
\caption{The integration contour and its deformation. For $l>0$, the real branch point is $\lambda_2=\Omega l$.
}
\label{fig:1}
\end{figure}

For fixed $l$, let $\gamma$ encircle the positive zeros of the characteristic function \Eq{2.4} counterclockwise. The argument principle gives
\eq{3.1}{E_0(s,\Omega)=\frac{\mu^{2s}}2\sum_{l=-\infty}^{\infty}\int_\gamma\frac{\dd \lambda}{2\pi i}\,(\lambda-\Omega l)^{1-2s}\pa_{\lambda}\ln\Phi_l(\lambda).
}
The contour $\ga$ is shown in Figure \ref{fig:1}. We deform this contour towards the imaginary axis. The cut of $(\lambda-\Omega l)^{1-2s}$ must be retained in this deformation. We take $\Omega>0$ in the following; for negative $\Omega$, the change $l\mapsto-l$ gives the same result.

We separate the angular $l=0$ sector and write
\eq{3.2}{E_0(s,\Omega)=E_A(s,\Omega)+E_B(s,\Omega)+E_{l=0}(s).}
The term $E_A$ comes from the imaginary axis, $\lambda=i\xi$, path $\ga_1$ in Figure \ref{fig:1}. The term $E_B$ comes from the real segment $0<\lambda<\Omega l$, $\ga_2$ in Figure \ref{fig:1}, which is present for $l>0$. The $l=0$ sector will be calculated directly from the eigenvalue sum in Sec.~\ref{T5}.

After summing the $l,-l$ contributions to part A and putting $\xi=lz$, we obtain
\eq{3.3}{E_A(s,\Omega)=-\frac{\mu^{2s}}{2\pi}\sum_{l=1}^{\infty}l^{1-2s}\int_0^\infty\dd z\,K_s(z,\Omega)\pa_z\ln\widehat{\Phi}_d(ilz),}
where
\eq{3.4}{\begin{aligned}
K_s(z,\Omega)&=(z^2+\Omega^2)^{1/2-s}h_s(z,\Omega),\\
h_s(z,\Omega)&=\sin\left[(1-2s)\left(\frac\pi2-\arctan\frac\Omega z\right)\right]\\
&\quad+\sin\left[(1-2s)\left(\frac\pi2+\arctan\frac\Omega z\right)\right].
\end{aligned}}
Equivalently, $K_s(z,\Omega)=2\cos(\pi s)\Re(z+i\Omega)^{1-2s}$. We shall use in particular
\eq{3.5}{K_0(z,\Omega)=2z.
}

Taking the discontinuity across the real cut gives
\eq{3.6}{\begin{aligned}
E_B(s,\Omega)&=\frac{\mu^{2s}\sin(2\pi s)}{2\pi}\sum_{l=1}^{\infty}l^{1-2s}\\
&\quad \int_0^\Omega\dd z\,(\Omega-z)^{1-2s}\pa_z\ln\Phi_d(lz).
\end{aligned}}

The deformation is understood first at fixed $l$ and nonzero $\Omega$. The imaginary-axis integral converges at infinity for $\Re s>1$, whereas the real-cut integral as written converges at the branch point for $\Re s<1$. To continue the latter, set $x=\Omega-z$ and let $h_l(x)$ denote the logarithmic derivative in \Eq{3.6} evaluated at $z=\Omega-x$. Subtracting its value at $x=0$ gives
\[
\begin{aligned}
&\int_0^\Omega\dd x\,x^{1-2s}h_l(x)\\
&\quad=\int_0^\Omega\dd x\,x^{1-2s}\bigl[h_l(x)-h_l(0)\bigr]\\
&\qquad+h_l(0)\frac{\Omega^{2-2s}}{2-2s}.
\end{aligned}
\]
The remaining integral converges for $\Re s<3/2$, and the pole at $s=1$ cancels against the sine in \Eq{3.6}. This is the continuation obtained by retaining the small contour around the branch point until its contribution is combined with the cut. The fixed-$l$ deformation can thus be made in $1<\Re s<3/2$; the angular sums are continued separately below.

\subsection{\label{T31}Separation of the two boundaries and their interaction}
On the imaginary axis, the characteristic function in \Eq{2.5} factorizes as
\eq{3.7}{\begin{aligned}
\widehat{\Phi}_d(ilz)&=\Phi_{A,K}(l,z;R_0)\Phi_{A,I}(l,z;R)[1-H_A(l,z)],\\
\Phi_{A,K}(l,z;r)&=z^lK_l(lzr),\qquad
\Phi_{A,I}(l,z;r)=z^{-l}I_l(lzr),\\
H_A(l,z)&=\frac{I_l(lzR_0)K_l(lzR)}{I_l(lzR)K_l(lzR_0)}.
\end{aligned}}
This factorization uses the normalization of $\widehat{\Phi}_d$ in \Eq{2.5}. The powers $z^l$ and $z^{-l}$ cancel in the product. For the logarithmic derivative, \Eq{3.7} is the additive decomposition
\eq{3.8}{\begin{aligned}
\ln\widehat{\Phi}_d(ilz)&=\ln\Phi_{A,K}(l,z;R_0)+\ln\Phi_{A,I}(l,z;R)\\
&\quad +\ln[1-H_A(l,z)].
\end{aligned}}
Thus $K_l$ describes the inner boundary, $I_l$ the outer boundary, and $1-H_A$ their interaction. Inserting \Eq{3.8} into \Eq{3.3} gives
\eq{3.9}{E_A(s)=E_{A,K}(s;R_0)+E_{A,I}(s;R)+E_{A,H}(s;R_0,R).}
For example, the two single-boundary terms are defined by
\eq{3.10}{\begin{aligned}
E_{A,X}(s;r)&=-\frac{\mu^{2s}}{2\pi}\sum_{l=1}^{\infty}l^{1-2s}\\
&\quad\times\int_0^\infty\dd z\,K_s(z,\Omega)\pa_z\ln\Phi_{A,X}(l,z;r),\\
&\quad X=K,I,
\end{aligned}}
and $E_{A,H}$ has the same kernel $K_s(z,\Omega)$ multiplying $\pa_z\ln(1-H_A)$.

The same separation is possible on the real segment in \Eq{3.6} and will be used in section \ref{T4}. With the real characteristic function of \Eq{2.4}, it reads
\eq{3.11}{\begin{gathered}
\Phi_d(lz)=\Phi_{B,Y}(l,z;R_0)\\
\times\Phi_{B,J}(l,z;R)[1-H_B(l,z)],\\
\Phi_{B,Y}(l,z;r)=-z^lY_l(lzr),\\
\Phi_{B,J}(l,z;r)=z^{-l}J_l(lzr),\\
H_B(l,z)=\frac{J_l(lzR_0)Y_l(lzR)}{J_l(lzR)Y_l(lzR_0)}.
\end{gathered}}
The minus sign in $\Phi_{B,Y}$ makes this factorization agree with the order of the Bessel functions in \Eq{2.4}. It does not affect its logarithmic derivative. Consequently,
\eq{3.12}{E_B(s)=E_{B,Y}(s;R_0)+E_{B,J}(s;R)+E_{B,H}(s;R_0,R).}
For the modes with  nonzero angular momentum, the full separation is therefore
\eq{3.13}{\begin{aligned}
E_A+E_B={}&E_{A,K}(R_0)+E_{A,I}(R)+E_{A,H}(R_0,R)\\
&+E_{B,Y}(R_0)+E_{B,J}(R)+E_{B,H}(R_0,R).
\end{aligned}}
The dependence on $s$ is suppressed only in this summary formula. We now continue part A, keeping its three terms separate.

\subsection{\label{T32}Part A: the large-angular-momentum subtraction}
The interaction term in \Eq{3.9} has no ultraviolet divergence. It needs no asymptotic subtraction. The two single-boundary terms do require a subtraction; we construct it from the uniform large-order expansion of the modified Bessel functions.
For a unit-radius argument, set
\eq{3.14}{t=(1+u^2)^{-1/2},\qquad \eta(u)=\sqrt{1+u^2}+\ln\frac{u}{1+\sqrt{1+u^2}}.}
The uniform large-order expansions are \cite{NIST:DLMF,AbramowitzStegun2010}
\eq{3.15}{\begin{aligned}
I_l(lu)&\sim\frac{e^{l\eta(u)}}{\sqrt{2\pi l}(1+u^2)^{1/4}}
\left[1+\frac{u_1(t)}l+\frac{u_2(t)}{l^2}+\cdots\right],\\
K_l(lu)&\sim\sqrt{\frac\pi{2l}}\frac{e^{-l\eta(u)}}{(1+u^2)^{1/4}}
\left[1+\frac{v_1(t)}l+\frac{v_2(t)}{l^2}+\cdots\right],
\end{aligned}}
with $v_j(t)=(-1)^j u_j(t)$.

The first coefficients needed here are
\eq{3.16}{u_1(t)=\frac{3t-5t^3}{24},\qquad
u_2(t)=\frac{81t^2-462t^4+385t^6}{1152}.}
Since the Bessel functions enter the energy in a logarithm, the series in square brackets must be re-expanded after taking its logarithm. Define
\eq{3.17}{\begin{gathered}
D_1(t)=u_1(t),\\
D_2(t)=u_2(t)-\frac12u_1(t)^2
=\frac{t^2-6t^4+5t^6}{16}.
\end{gathered}}
The resulting truncated logarithms are
\eq{3.18}{\begin{aligned}
\ln[u^{-l}I_l(lu)]^{\as}&=\sum_{k=-1}^{2}\frac{\widetilde u_k(l,u)}{l^k},\\
\ln[u^lK_l(lu)]^{\as}&=\sum_{k=-1}^{2}\frac{\widetilde v_k(l,u)}{l^k}.
\end{aligned}}
The superscript $\as$ means that the logarithm, not the Bessel function, has been truncated. Explicitly,
\eq{3.19}{\begin{aligned}
\widetilde u_{-1}&=\eta(u)-\ln u,&
\widetilde v_{-1}&=-\eta(u)+\ln u,\\
\widetilde u_0&=-\tfrac12\ln(2\pi l)-\tfrac14\ln(1+u^2),\\
\widetilde v_0&=\tfrac12\ln\frac\pi{2l}-\tfrac14\ln(1+u^2),\\
\widetilde u_1&=D_1(t),&\widetilde v_1&=-D_1(t),\\
\widetilde u_2&=D_2(t),&\widetilde v_2&=D_2(t).
\end{aligned}}
For a boundary of radius $r$, put $u=rz$. The functions defined in \Eq{3.7} then have the asymptotic logarithms
\eq{3.20}{\begin{aligned}
\ln\Phi_{A,I}^{\as}(l,z;r)&=l\ln r+\sum_{k=-1}^2\frac{\widetilde u_k(l,rz)}{l^k},\\
\ln\Phi_{A,K}^{\as}(l,z;r)&=-l\ln r+\sum_{k=-1}^2\frac{\widetilde v_k(l,rz)}{l^k}.
\end{aligned}}
The terms $\pm l\ln r$ are independent of $z$ and disappear from the logarithmic derivative. Writing them explicitly fixes the normalization in the subtraction.

We subtract and add \Eq{3.20} in each term \Eq{3.10}:
\eq{3.21}{E_{A,X}(s;r)=E_{A,X}^{\rm num}(s;r)+E_{A,X}^{\as}(s;r),\qquad X=K,I.}
The first term is
\eq{3.22}{\begin{aligned}
E_{A,X}^{\rm num}(s;r)&=-\frac{\mu^{2s}}{2\pi}\sum_{l=1}^{\infty}l^{1-2s}\int_0^\infty\dd z\,K_s(z,\Omega)\\
&\quad\times\pa_z\bigl[\ln\Phi_{A,X}(l,z;r)-\ln\Phi_{A,X}^{\as}(l,z;r)\bigr].
\end{aligned}}
The added term $E_{A,X}^{\as}$ is obtained by using $\ln\Phi_{A,X}^{\as}$ alone in \Eq{3.10}. This construction is applied separately to the inner and the outer boundary; it is not applied to $\ln(1-H_A)$.

\subsection{\label{T33}Part A: the finite numerical terms}
The difference in \Eq{3.22} has a convergent integral and angular sum at $s=0$. Using \Eq{3.5}, we can put $s=0$ directly and obtain
\eq{3.23}{\begin{aligned}
E_{A,X}^{\rm num}(r)&=-\frac1\pi\sum_{l=1}^{\infty}l\int_0^\infty\dd z\,z\pa_z\\
&\quad\times\bigl[\ln\Phi_{A,X}(l,z;r)-\ln\Phi_{A,X}^{\as}(l,z;r)\bigr].
\end{aligned}}
There is no $\Omega$ in this expression. The notation $\rm num$ means that the convergent expression can be evaluated numerically without analytic continuation.

The interaction term is also convergent at $s=0$. It becomes
\eq{3.24}{\begin{aligned}
E_{A,H}(R_0,R)&=-\frac1\pi\sum_{l=1}^{\infty}l\int_0^\infty\dd z\,z\pa_z\ln[1-H_A(l,z)]\\
&=\frac1\pi\sum_{l=1}^{\infty}l\int_0^\infty\dd z\,\ln[1-H_A(l,z)].
\end{aligned}}
The second line follows by integration by parts; its endpoint terms vanish. For $R_0<R$, $0<H_A<1$, and this interaction term is negative. It is independent of $\Omega$ and is the static interaction part of the nonzero angular modes. The angular $l=0$ sector has not yet been included.

Thus all three convergent contributions to part A,
\eq{3.25}{E_A^{\rm num}=E_{A,K}^{\rm num}(R_0)+E_{A,I}^{\rm num}(R)+E_{A,H}(R_0,R),}
are independent of rotation. The remaining calculation is the continuation of $E_{A,K}^{\as}(s;R_0)$ and $E_{A,I}^{\as}(s;R)$.

\subsection{\label{T34}Part A: explicit continuation in \texorpdfstring{$s$}{s} of the asymptotic terms}

The asymptotic terms follow by inserting \Eq{3.20} into \Eq{3.10}. For a boundary of radius $r$, put $v=\Omega r$. Using the outer-boundary coefficients of \Eq{3.19}, define
\eq{3.26}{\begin{gathered}
\mathcal Q_k(s,v)=\int_0^\infty\dd u\,K_s(u,v)\pa_u\widetilde u_k(l,u),\\
k=-1,0,1,2.
\end{gathered}}
The $l$-dependent constants disappear under the derivative, so $\mathcal Q_k$ is independent of $l$. The corresponding $K$ coefficients differ in sign for $k=-1,1$. Summing over $l$ gives
\eq{3.27}{E_{A,X}^{\as}(s;r)=-\frac{(\mu r)^{2s}}{2\pi r}\sum_{k=-1}^2\zeta(2s+k-1)\sigma_{X,k}\mathcal Q_k(s,v),}
where $\sigma_{I,k}=1$ for every $k$, $\sigma_{K,-1}=\sigma_{K,1}=-1$, and $\sigma_{K,0}=\sigma_{K,2}=1$. The Riemann zeta function results from the sum of $l^{1-2s-k}$.

The integrals are initially defined in their convergence strips. For instance, $1<\Re s<3/2$ works for $\mathcal Q_{-1}$ and $1/2<\Re s<3/2$ for $\mathcal Q_0$; the other coefficients are treated in their corresponding strips. Continuing these integrals to $s=0$ gives
\eq{3.28}{\begin{aligned}
\mathcal Q_{-1}(s,v)&=\frac1{2s}+\frac12+\ln2+v^2+O(s),\\
\mathcal Q_0(s,v)&=\frac\pi2+O(s),\\
\mathcal Q_1(s,v)&=-\frac1{8s}+\frac23-\frac14\ln2+O(s),\\
\mathcal Q_2(s,v)&=\frac\pi{128}+s\left[\frac{3\pi}{64}-4\pi A(v)\right]+O(s^2).
\end{aligned}}
We now give both the continuation at $v=0$ and the calculation of $A(v)$, so that the finite terms in this formula can be followed explicitly.

At $v=0$, $K_s(u,0)=2\cos(\pi s)u^{1-2s}$. The elementary beta integrals yield
\eq{3.29}{\begin{aligned}
\mathcal Q_{-1}(s,0)&=-\frac{\cos(\pi s)\Gamma(1/2-s)\Gamma(s-1)}{2\sqrt\pi},\\
\mathcal Q_0(s,0)&=\frac\pi2,\\
\mathcal Q_1(s,0)&=\frac{\cos(\pi s)(10s-3)\Gamma(s)\Gamma(3/2-s)}{12\sqrt\pi},\\
\mathcal Q_2(s,0)&=\frac\pi{128}(2s-1)^2(10s+1).
\end{aligned}}
These expressions supply the constant and pole terms in \Eq{3.28}. For nonzero $v$, the difference of the kernels at large $u$ is
\eq{3.30}{\begin{aligned}
K_s(u,v)-K_s(u,0)&=2\cos(\pi s)s(1-2s)v^2u^{-1-2s}\\
&\quad +O(u^{-3-2s}).
\end{aligned}}
Since $\pa_u\widetilde u_{-1}\to1$, the leading integral in this difference gives the additional $v^2$ in $\mathcal Q_{-1}$. For $\mathcal Q_0$ and $\mathcal Q_1$, the corresponding differences are $O(s)$ and do not change the displayed finite terms.

For $k=2$, the angular factor has a pole,
\eq{3.31}{\zeta(1+2s)=\frac1{2s}+\gamma_E+O(s).}
We must therefore retain the integral \Eq{3.26} through first order in $s$. Expanding its kernel gives
\eq{3.32}{\begin{aligned}
K_s(u,v)&=2u+s\bigl[-2u\ln(u^2+v^2)\\
&\quad+4v\arctan\frac vu\bigr]+O(s^2),\\
\pa_u\widetilde u_2&=-\frac{u(u^4-10u^2+4)}{8(1+u^2)^4}.
\end{aligned}}
The $v$-dependent difference of the $O(s)$ integrals is convergent and gives
\eq{3.33}{\begin{aligned}
A(v)&=-\frac1{4\pi}\int_0^\infty\dd u\,\pa_u\widetilde u_2\\
&\quad\times\left[-2u\ln\left(1+\frac{v^2}{u^2}\right)+4v\arctan\frac vu\right]\\
&=\frac1{256}\left[\frac{v^2-7v-3}{(1+v)^2}+\ln(1+v)+3\right].
\end{aligned}}
In particular, $A(0)=0$. This gives the last line of \Eq{3.28}. The term linear in $s$ cannot be dropped before multiplying by \Eq{3.31}. This is the omission in the passage from Eq.~(31) to Eq.~(32) of our earlier disk paper \cite{bord25-150-52001}: the radial integral was replaced by its value at $s=0$, although the angular sum has a pole. In the present normalization, its full expansion gives the finite term $-(3+\gamma_E)/256+A(v)$ in \Eq{3.34}, rather than only $-\gamma_E/256$. The pole coefficient is unchanged.

To display how the pole and finite terms arise, let $e_{I,k}$ denote the $k$th term of \Eq{3.27} at $r=\mu=1$. The four contributions are
\eq{3.34}{\begin{aligned}
e_{I,-1}&=-\frac{\zeta'(-2)}{2\pi}+O(s),\\
e_{I,0}&=\frac1{48}+O(s),\\
e_{I,1}&=-\frac1{32\pi s}+\frac1{6\pi}-\frac{\ln(4\pi)}{16\pi}+O(s),\\
e_{I,2}&=-\frac1{512s}-\frac{3+\gamma_E}{256}+A(v)+O(s).
\end{aligned}}
For the $K$ boundary, the terms with $k=-1$ and $k=1$ change sign, while those with $k=0,2$ do not. Although $\mathcal Q_{-1}$ contains $v^2$, this does not give a finite rotational term here because $\zeta(-2)=0$. The finite dependence on $v$ in the asymptotic energy comes from $k=2$.

We write the continued single-boundary terms as
\eq{3.35}{\begin{gathered}
E_{A,X}^{\as}(s;r)=\frac{E_{A,X}^{\as,\rm pp}(r)}s+E_{A,X}^{\as,\reg}(r)+O(s),\\
X=I,K.
\end{gathered}}
The notation $\rm pp$ denotes the coefficient of $1/s$. Explicitly,
\eq{3.36}{\begin{aligned}
E_{A,I}^{\as,\rm pp}(r)&=\frac{P_I}r,&P_I&=-\frac1{32\pi}-\frac1{512},\\
E_{A,K}^{\as,\rm pp}(r)&=\frac{P_K}r,&P_K&=\frac1{32\pi}-\frac1{512}.
\end{aligned}}
Define the finite constants
\eq{3.37}{\begin{aligned}
C_I&=-\frac{\zeta'(-2)}{2\pi}+\frac1{48}+\frac1{6\pi}-\frac{\ln(4\pi)}{16\pi}-\frac{3+\gamma_E}{256},\\
C_K&=\frac{\zeta'(-2)}{2\pi}+\frac1{48}-\frac1{6\pi}+\frac{\ln(4\pi)}{16\pi}-\frac{3+\gamma_E}{256}.
\end{aligned}}
Restoring the factor $(\mu r)^{2s}/r$ in \Eq{3.27}, the finite contributions are
\eq{3.38}{\begin{aligned}
E_{A,I}^{\as,\reg}(R)&=\frac1R\left[C_I+A(\Omega R)+2P_I\ln(\mu R)\right],\\
E_{A,K}^{\as,\reg}(R_0)&=\frac1{R_0}\left[C_K+A(\Omega R_0)+2P_K\ln(\mu R_0)\right],
\end{aligned}}
where $A(\Om R)$ is defined in \Eq{3.33}.
This completes the analytic continuation of the two asymptotic terms. The same pole terms occur without rotation.

\subsection{\label{T35}Summary of part A}
Keeping the pole coefficient separate, the result is
\eq{3.39}{E_A(s)=\frac{E_A^{\rm pp}}s+E_A^{\rm num}+E_A^{\as,\reg}+O(s),}
where
\eq{3.40}{\begin{aligned}
E_A^{\rm pp}&=\frac{P_K}{R_0}+\frac{P_I}R,\\
E_A^{\rm num}&=E_{A,K}^{\rm num}(R_0)+E_{A,I}^{\rm num}(R)+E_{A,H}(R_0,R),\\
E_A^{\as,\reg}&=E_{A,K}^{\as,\reg}(R_0)+E_{A,I}^{\as,\reg}(R).
\end{aligned}}
The pole terms are given in \Eq{3.36}. The two numerical single-boundary terms are given by \Eq{3.23}, the static interaction by \Eq{3.24}, and the two finite asymptotic terms by \Eq{3.38}. This separation specifies both what requires numerical evaluation and where the rotational dependence remains after continuation.

\section{\label{T4}Part B: the real-cut contribution}
We return to \Eq{3.6} and the boundary separation \Eq{3.12}. On the cut, put $p=1-2s$. The values on its upper and lower lips are
\eq{4.1}{\begin{gathered}
(k-\Omega l)^p_+=e^{i\pi p}(\Omega l-k)^p,\\
(k-\Omega l)^p_-=e^{-i\pi p}(\Omega l-k)^p.
\end{gathered}}
The excluded cut is traversed clockwise, with its upper lip running from $0$ to $\Omega l$. Its discontinuity gives the positive prefactor $\sin(2\pi s)/(2\pi)$ in \Eq{3.6}. This corrects the sign in Eqs.~(41)--(42) of the earlier disk paper \cite{bord25-150-52001}. Also, the elementary primitive in its Eq.~(50) is a hyperbolic arctangent, as displayed in \Eq{4.6} below.

For $0<z<\Omega$ and $\Omega R<1$, both Bessel arguments are below their large-order turning points. We use their large-order expansions in this interval and re-expand the logarithms, as for part A. Let
\eq{4.2}{\pa_z\ln\Phi_{B,X}(l,z;r)\sim\sum_{k=-1}^2l^{-k}V'_{X,k}(z;r),\qquad X=J,Y.}
Subtracting and adding these terms separates each single-boundary contribution into a convergent remainder and an asymptotic part. The remainder is finite at $s=0$ and is multiplied by $\sin(2\pi s)$, so it vanishes in the limit. The interaction term $E_{B,H}$ is also finite before multiplication by the sine and gives no contribution at $s=0$.

There remain the added asymptotic terms. The angular sum gives
\eq{4.3}{\begin{aligned}
E_{B,X}^{\as}(s;r)&=\frac{\mu^{2s}\sin(2\pi s)}{2\pi}\sum_{k=-1}^2\zeta(2s+k-1)\\
&\quad\times\int_0^\Omega\dd z\,(\Omega-z)^{1-2s}V'_{X,k}(z;r).
\end{aligned}}
The $z$ integrals in this expression are regular at $s=0$. Therefore we need only the pole of the angular sum. It occurs for $k=2$, and
\eq{4.4}{\lim_{s\to0}\frac{\sin(2\pi s)}{2\pi}\zeta(1+2s)=\frac12.}
The unit-radius logarithmic coefficient is the same for $J$ and $Y$:
\eq{4.5}{\begin{gathered}
V_{J,2}(u)=V_{Y,2}(u)=D_2\bigl((1-u^2)^{-1/2}\bigr),\\
V'_{J,2}(u)=V'_{Y,2}(u)=\frac{u(u^4+10u^2+4)}{8(1-u^2)^4}.
\end{gathered}}
Consequently, each boundary gives $B(\Omega r)/r$, with
\eq{4.6}{\begin{aligned}
B(v)&=\frac12\int_0^v\dd u\,(v-u)\frac{u(u^4+10u^2+4)}{8(1-u^2)^4}\\
&=\frac1{256}\left[\frac{v(1+9v^2)}{(1-v^2)^2}-\mathop{\rm artanh}v\right].
\end{aligned}}
In the notation of \Eq{3.12}, the result is
\eq{4.7}{\begin{gathered}
E_{B,Y}(R_0)=\frac{B(\Omega R_0)}{R_0},\\
E_{B,J}(R)=\frac{B(\Omega R)}R,\\
E_{B,H}(R_0,R)=0.
\end{gathered}}
Thus part B is finite and additive over the two boundaries. It has no remaining $1/s$ pole; only the pole of the intermediate angular sum was needed to obtain its finite value.

\section{\label{T5}The angular \texorpdfstring{$l=0$}{l=0} sector}
The preceding sections contain only $l\ne0$. The label $l=0$ specifies zero angular momentum, not a zero eigenfrequency: every $\lambda_{0,n}$ is positive. For $l=0$, rotation drops out of \Eq{2.7}, and it is convenient to return to the eigenvalue sum,
\eq{5.1}{E_{l=0}(s)=\frac{\mu^{2s}}2\sum_{n=1}^{\infty}\lambda_{0,n}^{1-2s}.}
For the annulus, $\lambda_{0,n}$ are the positive zeros of the Bessel cross-product
\eq{5.2}{J_0(\lambda R_0)Y_0(\lambda R)-Y_0(\lambda R_0)J_0(\lambda R)=0.}
The large-zero expansion for this cross-product is given in Sec.~10.21(x) of the DLMF \cite{NIST:DLMF}; see Eqs.~10.21.50 and~10.21.51. With $d=R-R_0$, its first two terms are
\eq{5.3}{\lambda_{0,n}=an+\frac bn+O(n^{-3}),\qquad
a=\frac\pi d,\qquad b=-\frac{d}{8\pi RR_0}.}
These are dimensional eigenvalues; neither radius has been set to one.

We subtract these terms in the regularized summand and add their sums analytically:
\eq{5.4}{E_{l=0}(s)=E_{l=0}^{\rm num}(s)+E_{l=0}^{\as}(s),}
where
\eq{5.5}{\begin{aligned}
E_{l=0}^{\rm num}(s)&=\frac{\mu^{2s}}2\sum_{n=1}^{\infty}\\
&\quad\times\bigl[\lambda_{0,n}^{1-2s}-(an)^{1-2s}\\
&\qquad-(1-2s)\frac bn(an)^{-2s}\bigr],\\
E_{l=0}^{\as}(s)&=\frac{\mu^{2s}}2\bigl[a^{1-2s}\zeta(2s-1)\\
&\quad+(1-2s)b\,a^{-2s}\zeta(1+2s)\bigr].
\end{aligned}}
The numerical remainder is convergent at $s=0$, giving
\eq{5.6}{E_{l=0}^{\rm num}=\frac12\sum_{n=1}^{\infty}\left(\lambda_{0,n}-an-\frac bn\right).}
The second line of \Eq{5.5} provides the continuation explicitly. Expanding it gives
\eq{5.7}{E_{l=0}^{\as}(s)=\frac{b}{4s}-\frac a{24}+\frac b2\left[\gamma_E-1+\ln\frac\mu a\right]+O(s).}
In particular,
\eq{5.8}{\begin{gathered}
E_{l=0}^{\rm pp}=\frac b4=\frac1{32\pi}\left(\frac1R-\frac1{R_0}\right),\\
E_{l=0}^{\as,\reg}=-\frac a{24}+\frac b2\left[\gamma_E-1+\ln\frac\mu a\right].
\end{gathered}}
The finite contribution of the $l=0$ sector is $E_{l=0}^{\rm num}+E_{l=0}^{\as,\reg}$. Its pole cancels the opposite $1/(32\pi)$ terms of the two boundaries in \Eq{3.36}. Since part B has no pole, the remaining pole coefficient is
\eq{5.9}{E_A^{\rm pp}+E_{l=0}^{\rm pp}=-\frac1{512}\left(\frac1R+\frac1{R_0}\right).}
This coefficient is independent of $\Omega$, as stated after \Eq{2.7}. The disk $l=0$ sector is obtained instead from the zeros of $J_0$ and was treated in \cite{bord25-150-52001}.

\section{\label{T6}The renormalized vacuum energy}
We restrict renormalization to subtraction of the pole term, keeping the scale $\mu$ explicit. With the notation of \Eq{5.9}, this prescription is
\eq{6.1}{\begin{gathered}
E_0^{\ren}(\Omega)=\lim_{s\to0}\left[E_0(s,\Omega)-\frac{E_0^{\rm pp}}s\right],\\
E_0^{\rm pp}=-\frac1{512}\left(\frac1R+\frac1{R_0}\right).
\end{gathered}}
The calculations above give all the terms in this expression:
\eq{6.2}{\begin{aligned}
E_0^{\ren}(\Omega)={}&E_{A,K}^{\rm num}(R_0)+E_{A,I}^{\rm num}(R)+E_{A,H}(R_0,R)\\
&+E_{A,K}^{\as,\reg}(R_0)+E_{A,I}^{\as,\reg}(R)\\
&+E_{B,Y}(R_0)+E_{B,J}(R)\\
&+E_{l=0}^{\rm num}(R_0,R)+E_{l=0}^{\as,\reg}(R_0,R).
\end{aligned}}
The three terms in the first line are given by \Eq{3.23} and \Eq{3.24}; none depends on $\Omega$. The second line is given by \Eq{3.38} and contains the rotational function $A$, in addition to static constants and scale logarithms. The third line is given by \Eq{4.7} and contains the rotational function $B$. Both terms in the last line are independent of rotation and are given by \Eq{5.6} and \Eq{5.8}. The numerical remainder of the $l=0$ sector must be included together with its asymptotic finite part.

\begin{figure*}[t]
\includegraphics[width=\textwidth]{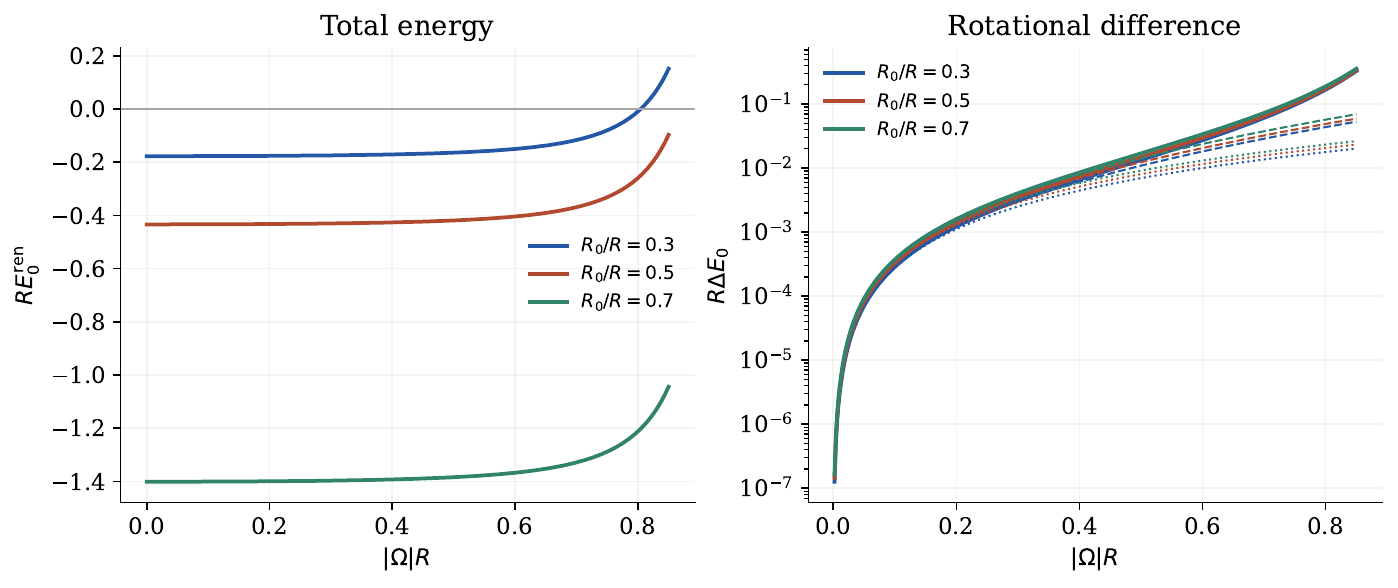}
\caption{Energy in the pole-subtraction prescription, with $\mu R=1$. Left: the total energy for three radius ratios. Right: the rotational energy shift $\Delta E_0(\Omega)$ from \Eq{6.3} for the same annuli; dotted and dashed curves retain, respectively, the $\Omega^2$ and $\Omega^2+\Omega^4$ terms. Plotting the difference separately exposes the rotational contribution when the negative static interaction dominates the total.}
\label{fig:rotation}
\end{figure*}

Only the second and third lines change when the angular velocity changes. It is therefore useful to write
\eq{6.3}{\begin{gathered}
E_0^{\ren}(\Omega)=E_0^{\ren}(0)+\Delta E_0(\Omega),\\
\Delta E_0(\Omega)=\frac{F(|\Omega|R_0)}{R_0}+\frac{F(|\Omega|R)}R,
\end{gathered}}
where the sum of the two rotational functions reduces to
\eq{6.4}{\begin{gathered}
F(v)=A(v)+B(v)=\frac{v^2(2v^2+3)}{128(1-v^2)^2}+\frac{\ln(1-v^2)}{512},\\
0\le v<1,
\end{gathered}}
where $A(v)$ was defined in \Eq{3.33} and $B(v)$ in \Eq{4.6}. Figure~\ref{fig:rotation} shows the total energy in the left panel and the rotational energy shift $\Delta E_0(\Omega)$ in the right panel.
This form makes the even dependence on $\Omega$ explicit. In particular,
\eq{6.5}{\begin{aligned}
A(v)&=\frac{11v^2}{512}-\frac{v^3}{24}+\frac{63v^4}{1024}-\frac{13v^5}{160}+O(v^6),\\
B(v)&=\frac{v^3}{24}+\frac{13v^5}{160}+O(v^7),\\
F(v)&=\frac{11v^2}{512}+\frac{63v^4}{1024}+\frac{155v^6}{1536}+O(v^8).
\end{aligned}}
The cubic terms cancel. Thus the corrected disk calculation does not contain a net $|\Omega|^3$ contribution. For the annulus the leading and next-to-leading terms are
\eq{6.6}{\begin{aligned}
\Delta E_0(\Omega)&=\frac{11\Omega^2}{512}(R+R_0)+\frac{63\Omega^4}{1024}(R^3+R_0^3)\\
&\quad +O\bigl(\Omega^6(R^5+R_0^5)\bigr).
\end{aligned}}
Both coefficients are positive. These are corrections to the finite spectral energy defined by \Eq{2.7} and \Eq{6.1}. Their value does not depend on $\mu$, since the pole being subtracted is independent of $\Omega$.

\section{\label{T7}Large radii and small angular velocity}
There are two useful large-radius limits. The first isolates the static Casimir interaction and recovers two parallel lines. The second keeps a finite tangential velocity and determines how the rotational boundary contribution approaches zero. A fixed nonzero angular velocity cannot be retained while taking the radii to infinity under $|\Omega|R<1$.

Introduce the gap and mean radius,
\eq{7.1}{\begin{gathered}
L=R-R_0,\qquad \rho=\frac{R+R_0}{2},\\
R=\rho+\frac L2,\qquad R_0=\rho-\frac L2.
\end{gathered}}
We take the limit \(\rho\to\infty\) with the gap \(L\) held fixed. The mean radius is useful because reflection across the middle of the gap eliminates odd powers of $L/\rho$ from the local radial eigenvalue expansion.

\subsection{\label{T71}The static interaction and the parallel-line limit}
First set $\Omega=0$. The term $E_{A,H}$ in \Eq{3.24} contains only $l\ge1$. For this limit it is helpful also to define the complete, convergent interaction,
\eq{7.2}{\begin{aligned}
E_{\rm int}(R_0,R)&=E_{A,H}(R_0,R)+E_{H,0}(R_0,R),\\
E_{H,0}(R_0,R)&=\frac1{2\pi}\int_0^\infty\dd\xi\,
\ln\left[1-\frac{I_0(\xi R_0)K_0(\xi R)}{I_0(\xi R)K_0(\xi R_0)}\right].
\end{aligned}}
Here $E_{H,0}$ is only the interaction within the $l=0$ sector; it is not the complete $E_{l=0}^{\ren}$ of Sec.~\ref{T5}.

At leading order, put $p=l/\rho$. The large-order expansion gives $H_A\to\exp[-2L\sqrt{p^2+\xi^2}]$, and the angular sum becomes a momentum integral. Therefore
\eq{7.3}{\begin{aligned}
E_{\rm int}&\sim\frac\rho\pi\int_0^\infty\dd p\int_0^\infty\dd\xi\,
\ln\left(1-e^{-2L\sqrt{p^2+\xi^2}}\right)\\
&=-\frac{\zeta(3)\rho}{8L^2}.
\end{aligned}}
Dividing by the mean circumference $2\pi\rho$ gives the familiar energy per length of two parallel Dirichlet lines, $-\zeta(3)/(16\pi L^2)$, in agreement with Eq.~(21) of Ref.~\cite{kara18-98-105009}.  In terms of the inner circumference, the first geometric correction to the proximity expression is already contained in $\rho=R_0+L/2$:
\eq{7.4}{\frac{E_{\rm int}}{2\pi R_0}=-\frac{\zeta(3)}{16\pi L^2}\left[1+\frac{L}{2R_0}+o\left(\frac{L}{R_0}\right)\right].}
This leading extensive contribution comes from the interaction. The isolated boundary terms vanish in this limit.

The separation of $l=0$ requires some care. Since $I_0(x)K_0(y)/[I_0(y)K_0(x)]\to e^{-2(y-x)}$ when both radii grow at fixed gap,
\eq{7.5}{E_{H,0}\longrightarrow\frac1{2\pi}\int_0^\infty\dd\xi\,\ln(1-e^{-2L\xi})=-\frac\pi{24L}.}
The endpoint term in replacing the $l\ge1$ sum by an integral has the opposite sign. More explicitly,
\eq{7.6}{E_{A,H}=-\frac{\zeta(3)\rho}{8L^2}+\frac\pi{24L}
+O\left(\frac{1+\ln(\rho/L)}\rho\right).}
Thus one must include the $l=0$ contribution before identifying the full parallel-line limit beyond its leading extensive term. Its constant cancels the $\pi/(24L)$ in \Eq{7.6}.

\subsection{\label{T72}The \texorpdfstring{$l=0$}{l=0} sector and the first curvature correction}

Eliminate the first radial derivative in \Eq{2.3} by setting $u(r)=\sqrt r\,\psi(r)$, and measure position from the middle of the gap with $x=r-\rho$. The resulting one-dimensional operator is
\eq{7.7}{H_l=-\pa_x^2+\frac{l^2-1/4}{(\rho+x)^2},\qquad -\frac L2<x<\frac L2.}
For $l=0$, its leading curvature potential is the constant $-1/(4\rho^2)$. The next term is odd in $x$ and has zero first-order expectation value in an interval eigenstate. Consequently, for fixed $n$,
\eq{7.8}{\lambda_{0,n}=\frac{\pi n}L-\frac{L}{8\pi n\rho^2}+O(\rho^{-4}).}
Inserting this expansion into the regularized sum, and continuing before taking $s=0$, gives
\eq{7.9}{\begin{aligned}
E_{l=0}(s)&=-\frac{L}{32\pi\rho^2s}-\frac\pi{24L}
\\
&\quad -\frac{L}{16\pi\rho^2}\left[\gamma_E-1+\ln\frac{\mu L}\pi\right]
+O(s,\rho^{-4}).
\end{aligned}}
The leading finite term is the Dirichlet interval energy. The next term is its curvature correction in the same pole-subtraction prescription as the complete energy. It retains the scale dependence of this separately continued sector.

Including all angular momenta gives the static expansion
\eq{7.10}{E_0^{\ren}(0)=-\frac{\zeta(3)\rho}{8L^2}
+\frac{1+6\zeta(3)-4\ln(4\mu L)}{512\rho}
+O\left(\frac{L^2}{\rho^3}\right).}
The first term is \Eq{7.3}; the second is the first curvature correction to the complete finite part. A radial perturbation derivation is given in Appendix~\ref{app:curvature}. Its scale derivative is $-1/(128\rho)$.
There is no constant term in \Eq{7.10}; the cancellation described after \Eq{7.6} is essential for this result.

\subsection{\label{T73}The rotational boundary terms at fixed tangential velocity}
Now keep $v=|\Omega|\rho$ fixed, away from one. At finite radius the restriction is $v(1+L/(2\rho))<1$; hence $|\Omega|=v/\rho$ tends to zero. The part depending on rotation follows entirely from the two additive boundary terms in \Eq{6.3}. Their expansion is
\eq{7.11}{\begin{aligned}
\Delta E_0&=\frac{2F(v)}\rho
\\
&\quad +\frac{L^2}{4\rho^3}\left[2F(v)-2vF'(v)+v^2F''(v)\right]
+O\left(\frac{L^4}{\rho^5}\right).
\end{aligned}}
It is explicit at every radius through \Eq{6.4}. The interaction and the $l=0$ sector make no contribution to this difference. For small $v$,
\eq{7.12}{\begin{aligned}
\Delta E_0&=\frac{11v^2}{256\rho}+\frac{63v^4}{512\rho}
+\frac{189v^4L^2}{2048\rho^3}
\\
&\quad +O\left(\frac{v^6}\rho,\frac{v^6L^2}{\rho^3},\frac{v^4L^4}{\rho^5}\right).
\end{aligned}}
There is no $v^2L^2/\rho^3$ term: the leading quadratic contribution in \Eq{6.6} is exactly proportional to $R+R_0=2\rho$. The total rotational difference tends to zero as $1/\rho$, and its value per mean circumference tends to zero as $1/\rho^2$. It supplies no nonzero rotational correction to the parallel-line energy density in this limit.

If the fixed tangential velocity is defined at the outer boundary instead, $w=|\Omega|R$, the exact relation is
\eq{7.13}{\Delta E_0=\frac{F(w)}R+\frac{F(w(1-L/R))}{R-L}.}
It has the same leading limit, $2F(w)/R$. Using the mean radius in \Eq{7.11} simply organizes the corrections symmetrically.

\begin{figure*}[t]
\includegraphics[width=\textwidth]{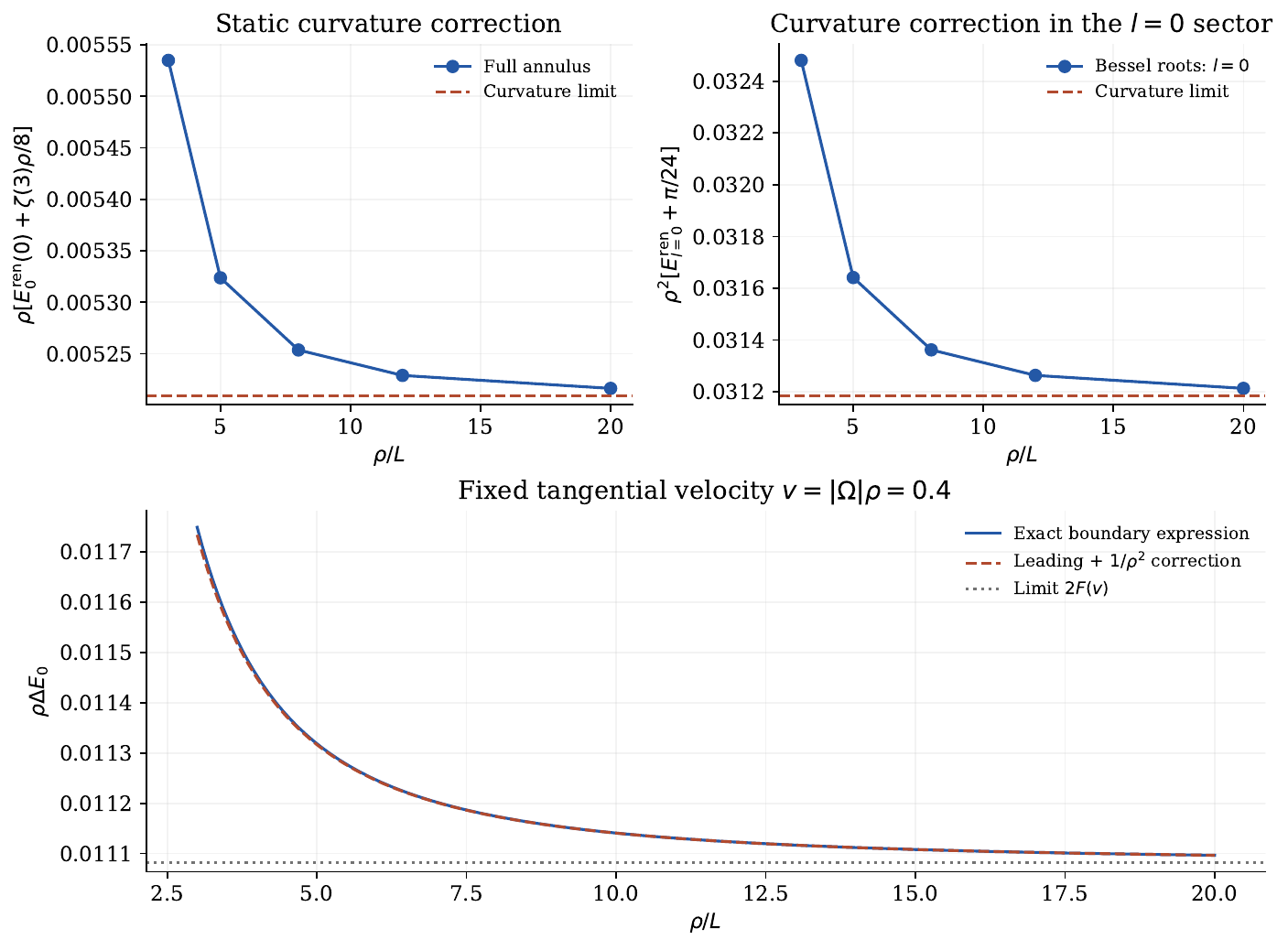}
\caption{Large-radius tests with $L=\mu=1$. Upper left: the static residual $\rho[E_0^{\ren}(0)+\zeta(3)\rho/8]$, compared with the curvature coefficient in \Eq{7.10}. Upper right: the scaled $l=0$ residual $\rho^2[E_{l=0}^{\ren}+\pi/24]$, compared with \Eq{7.9}. The points use numerical interaction integrals and Bessel roots. Bottom: $\rho\Delta E_0$ at fixed $v=0.4$, compared with $2F(v)$ and the next term of \Eq{7.11}. These residuals expose the corrections that are hidden by the leading energy.}
\label{fig:limits}
\end{figure*}

\section{\label{T8}Discussion and conclusions}

In this paper we calculated the vacuum energy of a massless scalar field with Dirichlet conditions on two concentric circles in a rotating frame. The calculation was performed in $(2+1)$ dimensions. The annular geometry allowed us to separate the contributions associated with the two boundaries from their finite interaction and to study the limit of large radii at fixed separation. For each contribution, the analytic continuation was carried out explicitly. The pole of the regularized energy is independent of rotation, so its subtraction is the same as in the static problem, $\Omega=0$.

The calculation also corrects the finite rotational contribution obtained previously for a disk \cite{bord25-150-52001}. In the asymptotic part of the imaginary-axis integral, the term linear in the regularization parameter must be retained before multiplication by the pole of the angular sum. Together with the corrected orientation of the real-axis cut, this changes the finite result. The odd powers of $|\Omega|$ in parts A and B cancel. The complete rotational contribution is an even analytic function for $|\Omega|R<1$, given by \Eq{6.3} and \Eq{6.4}. Its leading and next-to-leading terms are proportional to $\Omega^2$ and $\Omega^4$, respectively, and both have positive coefficients. The negative cubic contribution found in the earlier calculation is therefore absent from the complete energy.

All dependence on rotation is contained in two additive boundary terms. The convergent interaction and the $l=0$ sector are independent of $\Omega$. Nevertheless, the $l=0$ sector is essential for the static energy: its pole cancels part of the residues from the nonzero angular momenta, and its finite interval contribution cancels the endpoint term in their large-radius expansion. This cancellation is necessary to recover the parallel-line limit without a spurious constant term.

At large radii and fixed gap, the leading static energy per mean circumference becomes the Casimir energy per length of two parallel Dirichlet lines. Expressing the mean circumference through the inner radius gives the relative correction $L/(2R_0)$ in \Eq{7.4}. This is the geometric term associated with the usual proximity construction, historically called the Proximity Force Theorem. The next curvature contribution is given explicitly in \Eq{7.10}. In the present low-dimensional problem it contains a logarithm, whose dependence on the subtraction scale agrees with the pole of the full energy. In the mean-radius representation this term is of relative order $(L/\rho)^2$, while the linear geometric term has already been absorbed into $\rho=R_0+L/2$.

The large-radius limit with fixed tangential velocity has a different purpose. The angular velocity then tends to zero, and the rotational boundary contribution decreases as $1/\rho$. Per unit mean circumference it decreases as $1/\rho^2$. Thus the finite rotational term found for the annulus disappears in the parallel-line energy density. The explicit expansion \Eq{7.11} also shows how this limit is approached and separates it from a small-angular-velocity expansion at fixed radii.

The interpretation of the rotational term requires the definition of the regularized energy to be kept explicit. The frequency-based zeta prescription used here gives the finite difference \Eq{6.3}. If the same zeta weight $(\mu/\lambda_{l,n})^{2s}$ is used for both members of each $l,-l$ pair, the frequency shifts cancel before continuation and the rotational difference vanishes. In the domain $|\Omega|R<1$, the positive-frequency subspaces coincide and the vacuum state is unchanged. The nonzero result obtained with frequency powers is therefore a finite contribution associated with the chosen spectral prescription. Its interpretation as a mechanical moment of inertia requires an additional condition fixing the finite boundary energy. Within the frequency-zeta prescription, the positive rotational correction provides no indication of a minimum at nonzero angular velocity.

Related plate calculations use different methods and definitions of energy. Prokhorov's master's thesis \cite{prokhorov2026diploma} employs a local expansion across the cavity, asymptotic Airy modes, and a normalized stress-tensor calculation. It is formulated in $(3+1)$ dimensions, so a direct comparison of its numerical correction with the present $(2+1)$-dimensional result is not possible. Bezerra, Mota, and Muniz \cite{beze14-89-044015} considered a plate cavity in the weak gravitational field of a slowly rotating source. Their rotational correction is coupled to the gravitational field and disappears when that field is removed. Their result concerns a proper local energy density in a different background and therefore does not fix the flat-space boundary term calculated here.

An extension to $(3+1)$ dimensions would require including the axial momentum integral before completing the analytic continuation. It would permit a quantitative comparison with plate calculations in that dimension. The separation developed here also provides a useful starting point for studying additional backgrounds or boundary conditions for which rotation changes the spectrum beyond the additive angular-momentum shift.
\par\medskip

\appendix
\renewcommand{\theequation}{\thesection.\arabic{equation}}
\section{\label{app:curvature}Static curvature correction from radial perturbation theory}
Here we use the definitions introduced in \Eq{7.1} for the gap $L$ and the mean radius $\rho$.

For $k=l/\rho$ held fixed, the transformed radial operator \Eq{7.7} has the expansion
\eq{A.1}{H_l=-\pa_x^2+k^2-\frac{2k^2x}\rho+\frac{3k^2x^2-1/4}{\rho^2}+O(\rho^{-3}).}

Applying standard eigenvalue perturbation theory to the Dirichlet problem on \((-L/2,L/2)\) gives
\eq{A.2}{\begin{aligned}
\lambda_{l,n}^2&=k^2+a_n^2+\frac{C_n(k)}{\rho^2}+O(\rho^{-4}), \\
C_n(k)&=-\frac14+k^2\left(\frac{L^2}4-\frac{3}{2a_n^2}\right)
+k^4\left(\frac{L^2}{12a_n^2}-\frac{5}{4a_n^4}\right),\\
a_n&=\frac{\pi n}{L}.
\end{aligned}}

As the mean radius of the annulus grows ($\rho\to\infty$), the discrete set of angular momenta \(k = l/\rho\) becomes dense enough to be treated as a continuous variable, allowing the discrete sum over \(l\) to be replaced by an integral over \(k\),
	\begin{equation*}
		\sum_{l=-\infty}^{\infty} (\dots) \longrightarrow \rho \int_{-\infty}^{\infty} dk \, (\dots) = 2\rho \int_{0}^{\infty} dk \, (\dots).
	\end{equation*}

	The discrepancy between the discrete sum and the continuous integral is exponentially small in \(\rho/L\).

In the static case ($\Omega = 0$), the zeta-regularized vacuum energy in \Eq{2.7} reads:
\eq{A.3}{
	E_0(s, 0) = \frac{\mu^{2s}}{2} \sum_{l=-\infty}^{\infty} \sum_{n=1}^{\infty} \left( \lambda_{l,n}^2 \right)^{\frac{1}{2}-s}.
}
Substituting the expansion of $\lambda_{l,n}^2$ from Eq.~(A.2) and expanding for large $\rho$ gives
\eq{A.4}{\begin{aligned}
\left( \lambda_{l,n}^2 \right)^{\frac{1}{2}-s} &=
	 (k^2 + a_n^2)^{\frac{1}{2}-s}\\
&\quad+ \frac{1 - 2s}{2\rho^2} \frac{C_n(k)}{(k^2 + a_n^2)^{\frac{1}{2}+s}} + {\mathcal O}(\rho^{-4}).
\end{aligned}}

The second term in \Eq{A.4} gives the leading curvature correction to the regularized energy:

\eq{A.5}{\delta E(s)=\frac{1-2s}{2\rho}\mu^{2s}\sum_{n=1}^\infty
\int_0^\infty\frac{C_n(k)\dd k}{(k^2+a_n^2)^{1/2+s}}.}
Performing the beta integrals first, in their convergence half-plane, gives
\eq{A.6}{\begin{aligned}
\delta E(s)&=\frac{1-2s}{2\rho}\left(\frac{\mu L}\pi\right)^{2s}
\\
&\quad\times\left[U(s)\zeta(2s)+\pi^2 V(s)\zeta(2s-2)\right],\\
U(s)&=-\frac{\sqrt\pi(2s+1)\Gamma(s-2)}{16\Gamma(s-1/2)},\\
V(s)&=\frac{\sqrt\pi(2s-3)\Gamma(s-2)}{32\Gamma(s+1/2)}.
\end{aligned}}
The continuation of this expression is
\eq{A.7}{\delta E(s)=-\frac1{256\rho s}
+\frac{1+6\zeta(3)-4\ln(4\mu L)}{512\rho}+O(s).}
The pole agrees with \Eq{6.1} at this order, and its finite part gives the second term of \Eq{7.10}.

\end{document}